\documentclass[11pt,a4paper]{article}

\usepackage[utf8]{inputenc}
\usepackage[T1]{fontenc}
\usepackage{lmodern}

\usepackage[margin=2.5cm]{geometry}
\usepackage{setspace}
\usepackage[english]{babel}

\usepackage{amsmath,amssymb,amsfonts}

\usepackage{booktabs}
\usepackage{tabularx}
\usepackage{multirow}

\usepackage{graphicx}
\graphicspath{{assets/figures/}}
\usepackage{subcaption}
\usepackage{float}

\usepackage{csquotes}
\usepackage[style=authoryear,backend=biber,natbib=true,maxcitenames=2,giveninits=true,uniquename=init]{biblatex}
\DeclareSourcemap{
  \maps[datatype=bibtex]{
    \map{
      \step[fieldsource=journaltitle, match=\regexp{^ArXiv\sPrepr}, final]
      \step[fieldset=journaltitle, null]
      \step[typesource=article, typetarget=online]
    }
  }
}

\usepackage{authblk}
\usepackage{hyperref}
\usepackage{orcidlink}
\hypersetup{
    colorlinks=true,
    linkcolor=blue!60!black,
    citecolor=green!50!black,
    urlcolor=blue!70!black
}
\usepackage[nameinlink,capitalize]{cleveref}
\crefname{appendix}{Supplementary Section}{Supplementary Sections}
\Crefname{appendix}{Supplementary Section}{Supplementary Sections}

\usepackage{xcolor}
\usepackage{enumitem}

\usepackage{listings}
\usepackage{todonotes}

\title{Prenomen: Conditioning a Local LLM on Name--Gender Dictionaries to Infer Author Gender}
\author{Olivier Philippe\,\orcidlink{0000-0003-3180-2025}}
\author{Andrés Felipe Castro Torres\,\orcidlink{0000-0003-1032-3869}}
\author{Claudia Rosas Mendoza\,\orcidlink{0000-0002-7814-0359}}
\affil{Barcelona Supercomputing Center (BSC), Barcelona, Spain}

\date{\today}

\begin{document}

\maketitle

\begin{abstract}
Prenomen is an open-source pipeline that infers author gender from names by conditioning a locally served large language model (LLM) on the frequency evidence of name--gender dictionaries, and that bypasses the model when that evidence reaches a threshold.
Prior work has compared LLMs with dictionaries and commercial services as alternatives; here the sources are combined and the contribution of each is measured on five gold sets.
On the public gold data of three earlier tool comparisons, Prenomen matches Genderize and Gender API on identical names, at 94.0--97.9\% accuracy on answered names, and on full names it stands between the most recently published Gender API figure and GPT-4o.
On the Wikidata set of \citet{herrero-solanaInferringGenderAuthor2026}, every model run inside Prenomen, from 8B to 27B parameters, reaches a macro-$F_1$ of 0.941--0.954, at or above the best of the 25 local LLMs evaluated there.
An individual-level gold set of 666{,}176 authors, built by joining OpenAlex to the \emph{sex or gender} property of Wikidata through ORCID, yields 98.2\% accuracy; withholding the last name for a sample of 47{,}060 authors leaves accuracy on answered names unchanged.
The effect of the dictionaries depends on the model.
For models that abstain, they raise coverage with little change in accuracy: for Qwen3.6-27B on the name--country pairs of \citet{herrero-solanaInferringGenderAuthor2026}, coverage rises from 93.0\% to 96.5\%.
For models that answer nearly every name, they raise accuracy instead.
The dictionaries also answer 64\% of the gold set without a model call, and models of 8--9B parameters keep parity with the commercial services.
Prenomen is released as open-source software for anyone to deploy \citep{philippePrenomenHybridDictionary2026}.
\end{abstract}


\section{Introduction}\label{sec:introduction}

Large-scale studies of the scientific workforce routinely require the gender of authors as a variable \citep{robinson-garciaUseInformetricMethods2025}: to measure participation gaps \citep{holmanGenderGapScience2018,huangHistoricalComparisonGender2020}, collaboration patterns \citep{torreUnevenEffectsGender2025a}, citation disparities \citep{westRoleGenderScholarly2013}.
The dependence is often explicit: \citet{liuGenderInequalitySelfpublication2023} infer the gender of 81{,}000 journal editors algorithmically in order to measure editorial representation and self-publication, and \citet{zhangEditorialPeerReview2026} carry author gender as a covariate across 110{,}303 manuscript submissions at two elite general science journals.
Gender is personal information, and unlike affiliation or publication history it is rarely disclosed in the structured records that bibliographic databases collect.
Because those databases carry no gender field, the attribute is inferred after the fact, almost always from the author's given name.
At the scale of a corpus such as OpenAlex \citep{priemOpenAlexFullyopenIndex2022}, which lists on the order of $10^8$ distinct authors, this inference is a non-trivial engineering problem as well as a measurement one.
Labelling a corpus of this size through a commercial service is charged per name and requires sending author names to a third party, so an approach that runs a small open model on local hardware is preferable.

The dominant approach infers gender from name--gender dictionaries that map a name, often conditioned on country, to an empirical gender frequency \citep{lax-martinezExpandingWorldGenderName2023}.
Dictionaries are fast and transparent, but they return no answer for names they do not contain, and they handle culturally specific conventions such as surname-first ordering poorly.
\citet{lockhartNamebasedDemographicInference2023} compare four gender-ascription tools against the self-identifications of 19{,}924 scholars and find that misgendering is not distributed evenly, but falls disproportionately on authors from groups under-represented in the data from which the tools derive their name--gender associations.
Large language models (LLMs) have recently been proposed as flexible annotators that can generalise beyond a fixed lexicon \citep{duttaWeAreConfident2024}, and for name-to-gender inference a fast-growing literature finds that they match or exceed the commercial services.
ChatGPT does so on Olympic athletes \citep{alexopoulosGenderInferenceCan2023}, GPT-4o on the Santamaría--Mihaljević benchmark \citep{dominguez-diazComparativeAnalysisAutomatic2024}, and, most recently, locally run open models from about 7B parameters upward on 194{,}535 Wikidata name--country pairs \citep{herrero-solanaInferringGenderAuthor2026}.

In these studies the LLM is used in place of the dictionaries and services and is scored against them; none of them combines the two.
What the model gains or loses when it is given the dictionary evidence, rather than asked to stand in for it, has not been measured.
Two further questions remain open: whether the parity holds for individual authors rather than for aggregated name--country pairs, and whether it rests on the model recognising notable people it saw during training, a risk \citet{herrero-solanaInferringGenderAuthor2026} raise for their own Wikidata set.
This paper addresses these questions in three steps.
First, we describe Prenomen, a hybrid pipeline that conditions a locally served open LLM on dictionary evidence and falls back to the dictionaries alone whenever they are conclusive (Section~\ref{sec:methodology}).
We isolate what each component contributes by scoring a dictionary-only baseline and an LLM-only re-run against the full pipeline on identical authors (Section~\ref{sec:incremental}).
Second, we benchmark Prenomen against both generations of tools, each on its own gold data: against the commercial services and the open-source \texttt{gender} R package on three earlier tool-comparison sets (Section~\ref{sec:benchmark}), against the published GPT figures on the full-name Santamaría set (Section~\ref{sec:llm_santamaria}), and against the 25 local open models of \citet{herrero-solanaInferringGenderAuthor2026} on their Wikidata set (Section~\ref{sec:herrero}).
Because three of their models also run inside Prenomen, that last comparison separates, model by model, what the prompt and serving set-up contribute from what the dictionaries contribute.
Third, we construct an independent, individual-level gold standard by linking authors through ORCID to Wikidata, whose curated \emph{sex or gender} property is not derived from names and so does not share the failure modes of the pipeline it evaluates (Section~\ref{sec:validation}), and we test it for memorisation by re-running a sample with the last name withheld (\cref{app:contamination}).
We conduct robustness checks by disabling the dictionary fast path (\cref{sec:ablation_bypass}), and by running Prenomen with six open models of different sizes and families (\cref{fig:operating_points}; four of them in \cref{tab:benchmark}).

\section{Related Work}\label{sec:related_work}

\paragraph{Name-based gender inference.}
Most large-scale gender inference relies on name--gender dictionaries or commercial services that return a gender and a confidence for a given name, optionally conditioned on country or region.
The World Gender-Name Dictionary 2.0 \citep{lax-martinezExpandingWorldGenderName2023} is a prominent open resource of this kind, mapping romanised names to country-specific gender frequencies, and it is the primary dictionary in Prenomen.
Commercial services such as Genderize and Gender API serve the same purpose at a price, and benchmark studies have documented their differing coverage, cost, and error profiles.
\citet{GenderGapSTEMPublicationAnalysisName_gender_inference2024} compare five services on 7{,}076 manually labelled names; \citet{seboPerformanceGenderDetection2021a} evaluate four tools on a multinational physician dataset; and \citet{vanheleneInferringGenderFirst2024} benchmark Genderize, Gender API, and the open-source \texttt{gender} R package on 32{,}968 gender-labelled clinical-trial authors, reporting 96.6\% and 96.1\% accuracy for the two commercial tools against below 86\% for the R package.
Each of these studies released its name-level gold data, which we re-use as an external test bed to benchmark Prenomen on identical names (Section~\ref{sec:benchmark}).
Critically for our purposes, \citet{vanheleneInferringGenderFirst2024} find error to be strongly uneven across regions: prediction is most accurate for German names, above 98\%, and least accurate for East Asian names, below 82\%.
We replicate the same regional breakdown on their data (Section~\ref{sec:benchmark}, \cref{fig:benchmark_regional}).
\citet{vanbuskirkOpenSourceCulturalConsensus2023} aggregate 36 public name--gender sources with a cultural-consensus model and, on the Santamaría--Mihaljević set, answer 97.0\% of names at 95.4\% accuracy, level with the commercial tools they compare against.
They also show where every lexical approach runs out: romanised Chinese names are far more often absent from all sources or only weakly gendered than English names, which motivates the specialist Chinese dictionaries in Prenomen.
\citet{guarigliamiglioreImprovingFairNamebased2025} start from the same World Gender-Name Dictionary and calibrate its decision threshold for each dataset, trading overall accuracy against the ratio of the $F_1$ scores for women and men, so that both genders are recognised about equally well.

\paragraph{LLMs for name-to-gender inference.}
LLMs are increasingly used as zero- or few-shot annotators for tasks that previously required human coders, because they label large corpora at a fraction of the cost and time of manual coding \citep{gilardiChatGPTOutperformsCrowd2023,ziemsCanLargeLanguage2024a,doAugmentedSocialScientist2024}.
The practice carries a specific risk: \citet{duttaWeAreConfident2024} find, for online sexism in political discourse, that an LLM's stated confidence does not necessarily reflect its accuracy, so that model output has to be validated against independent gold labels rather than against the confidence the model reports for itself.
A more recent line of work asks whether a general-purpose LLM can replace the dedicated name-to-gender services altogether.
\citet{alexopoulosGenderInferenceCan2023} find that ChatGPT matches or exceeds Namsor, Gender API, and Genderize on 134{,}732 Olympic athletes, although all tools, ChatGPT included, lose accuracy on East Asian names.
\citet{dominguez-diazComparativeAnalysisAutomatic2024} re-use the Santamaría--Mihaljević gold set on which we also benchmark, re-query the commercial services, and report 96.1\% accuracy for GPT-4o given full names, against 93.0\% for Namsor and 92.8\% for Gender API, while noting that the model almost never abstains.
\citet{goyanesAutomaticGenderDetection2024} turn the same comparison of ChatGPT, Namsor, and Gender API into a step-by-step procedure, with recommendations on how to report the results, for researchers without advanced computing skills.
These studies rely on a proprietary hosted model whose version and behaviour change over time, which limits reproducibility and brings back the per-call cost and data sharing of the commercial services.
Closest to our work, \citet{herrero-solanaInferringGenderAuthor2026} evaluate 25 locally run open models on 194{,}535 name--country pairs derived from Wikidata: the best reach a macro-$F_1$ of 0.94, models from about 7B parameters upward perform acceptably, and the WGND 2.0 lookup leaves 56.7\% of the pairs unclassified.
We depart from these studies in three respects.
First, we combine rather than contrast the two sources of evidence, conditioning the model on dictionary frequencies and skipping it when they are conclusive, and we measure what each contributes (Section~\ref{sec:incremental}).
Second, we validate at the level of individual authors, linking 666{,}176 of them to Wikidata through ORCID, rather than at the level of aggregated name--country pairs.
Third, we run three of their models inside Prenomen on their own gold set, which separates what the prompt and serving set-up contribute from what the dictionaries contribute, and we test our Wikidata validation for memorisation rather than only naming the risk (\cref{app:contamination}).

\section{Methodology}\label{sec:methodology}

\subsection{Hybrid dictionary--LLM inference}\label{sec:inference}
All results in this paper are obtained with Prenomen version 2.0.0 \citep{philippePrenomenHybridDictionary2026}.
The set of name--gender dictionaries is a configuration choice of the pipeline: any dictionary that maps a name to a gender and a frequency can be enabled or removed without changing the rest of the pipeline.
Four dictionaries are used in this study.
The World Gender-Name Dictionary 2.0 \citep{raffoWGND202023, lax-martinezExpandingWorldGenderName2023} provides global coverage of romanised names, conditioned on country.
Two specialist Chinese resources, a pinyin dictionary and a Chinese-character dictionary \citep{shiOpenDatasetChinese2025a}, are added because romanised Chinese names are those most often absent from, or only weakly gendered in, general-purpose sources \citep{vanbuskirkOpenSourceCulturalConsensus2023}.
A first-name dictionary built from the parsed Indian electoral rolls \citep{soodParsedIndianElectoral2022} is added for the same reason for Indian names.
\Cref{app:dictionaries} lists the sources and how each is keyed and read.

Each author enters the pipeline as a first name, an optional last name, and an optional list of affiliation country codes, or country of origin, depending on the data.
When a name is written in CJK characters, which carry no whitespace, we follow the surname-first convention and treat the leading character as the surname.
The country codes are retained as a regional hint for both the dictionaries and the model, because the same name can carry different gender associations across countries.

Each author is first looked up in the enabled dictionaries.
Every dictionary that contains the name returns a gender and a frequency ratio, the empirical fraction of occurrences carrying that gender.
The matched dictionaries are combined into a score for each gender $g \in \{\text{male}, \text{female}\}$,
\begin{equation}\label{eq:cdict}
  \sigma(g) = \frac{\sum_{s \in S} w_s\, p_s(g)}{\sum_{s \in S} w_s},
  \qquad
  p_s(g) =
  \begin{cases}
    f_s & \text{if source } s \text{ reports } g,\\
    1 - f_s & \text{otherwise,}
  \end{cases}
\end{equation}
where $\sigma(g)$ is the combined score for gender $g$, $S$ is the set of dictionaries that matched the name with a gender, $w_s$ is the reliability weight of source $s$, $p_s(g)$ is the probability that source $s$ assigns to $g$, and $f_s$ is the frequency ratio reported by source $s$, its empirical $P(\text{gender}\mid\text{name})$.
The dictionary verdict is the higher-scoring gender, $g^\star = \arg\max_g \sigma(g)$, and the dictionary confidence is its score, $c_{\text{dict}} = \sigma(g^\star) \in [0.5, 1]$, so a single matching source reduces to its own frequency ratio.
WGND has weight 1 and the narrow-scope specialist dictionaries weight 2: the Indian dictionary on its own, and the two Chinese resources jointly, whose weight is split between them when both match, so that a name found in both is not counted twice.
The score preserves the frequency magnitude rather than reducing the sources to an agreement ratio, so that a weak match cannot trigger the bypass described below.

The pipeline defines a bypass threshold $\tau$, a configuration parameter set to $\tau = 0.85$ in this study; its effect is examined in \cref{fig:tau_sweep}.
When the dictionary evidence alone is conclusive, that is, when $c_{\text{dict}} \geq \tau$, the dictionary verdict $g^\star$ is accepted with confidence $c_{\text{dict}}$ and the model is skipped entirely.
This \emph{dictionary bypass} resolves 64.1\% of the Wikidata gold set and 72.9--79.2\% of the three external sets without a model call, and concentrates GPU time on the genuinely ambiguous remainder.
The remaining authors are sent to an instruction-tuned open model, served locally with the vLLM inference engine \citep{kwon2023efficient}, which is asked to return a strict JSON object with one of three labels, \texttt{male}, \texttt{female}, or \texttt{not retrievable}, a confidence in $[0,1]$, and a categorical reasoning code.
The reasoning code records the primary basis of the prediction and takes one of five values: \texttt{empirical\_database} when the dictionary evidence is strong, \texttt{cultural\_origin} when regional naming conventions are decisive, \texttt{linguistic\_pattern} when the morphology or phonology of the name is used, \texttt{ambiguous} when the signals conflict or are weak, and \texttt{insufficient\_data} when no reliable determination can be made.
Crucially, the prompt is \emph{conditioned on the dictionary evidence}: it lists the matched sources and their frequency ratios, together with a scale for reading the ratios (near-certain at 0.90 and above, ambiguous below 0.60) and an instruction to apply linguistic knowledge only when the dictionary evidence is absent, weak, or contradictory.
The label returned for a name combines the lexical evidence with the model's own associations, which are used mainly for names the lexicon leaves unresolved.
Structured decoding constrains the output to the schema, and the final record carries the label and the model's own self-reported confidence $c_{\text{LLM}}$.
The full prompt template is reproduced in \cref{app:prompt}.

We run Prenomen with six open models from three families and from 8B to 27B parameters: Qwen3.6-27B \citep{qwen3.6-27b}, served in 8-bit precision, Qwen2.5-14B \citep{qwen_qwen25_2025}, Mistral-Nemo-12B \citep{MistralNeMoMistral}, Qwen3.5-9B \citep{qwen3.5}, Ministral-8B \citep{ministral32026}, and Llama3.1-8B \citep{grattafioriLlama3Herd2024}.
Every model receives the same prompt and the same dictionaries.
Where a result is reported for a single model it is Qwen3.6-27B, the largest of the six; \cref{fig:operating_points} compares all six, and \cref{tab:benchmark} four of them.

The pipeline therefore emits, for every author, one label and one confidence.
For a bypassed author the stored value is the dictionary confidence $c_{\text{dict}}$ of \cref{eq:cdict}, attached to the dictionary verdict $g^\star$, and the model is never consulted.
For an author sent to the model the stored value is the model's verbalised confidence $c_{\text{LLM}}$, retained unchanged.

\subsection{Scope of the inferred construct}\label{sec:scope}

A name carries a probabilistic association with the gender labels recorded; it is not an observation of anyone's gender identity.
What the pipeline estimates is therefore the gender label most likely to be associated with a name in these sources, and the accuracy figures below measure agreement with that label, not the validity of an inferred gender identity.

It is also the scope of every tool we compare against, commercial and LLM-based alike, all of which return binary labels \citep{vanbuskirkOpenSourceCulturalConsensus2023,dominguez-diazComparativeAnalysisAutomatic2024,herrero-solanaInferringGenderAuthor2026}.
The pipeline cannot identify non-binary authors.
Such authors are either mapped onto a binary label or abstained on, and neither outcome represents them.
Research questions that turn on non-binary participation need a different instrument, and we would discourage using name-based inference of any kind for them.

The intended use of Prenomen follows from this scope.
Its labels are meant for aggregate analyses, such as the share of women among the authors of a field, a country, or a period, and not for decisions about individual people, such as hiring, funding, promotion, or reviewer selection.
An individual label is a probabilistic statement about a name, and no author should be described as a woman or a man on the strength of it.
Aggregate estimates should be reported with the uncertainty of the labels, including the share of abstentions and the subgroup error rates of \cref{sec:subgroups}, which are uneven across countries.
The 295 authors of the Wikidata gold set recorded with a value other than \emph{male} or \emph{female} (Section~\ref{sec:validation}) are therefore excluded from scoring.
They are reported only as a count and are not part of the released gold set, because each of them could be singled out from a given name, affiliation countries and label.

\subsection{External benchmarks against prior tool comparisons}\label{sec:benchmark_method}

Three prior studies that benchmarked name-to-gender tools released their name-level gold data: \citet{GenderGapSTEMPublicationAnalysisName_gender_inference2024}, \citet{seboPerformanceGenderDetection2021a}, and the HemOnc clinical-trialist set of \citet{vanheleneInferringGenderFirst2024}.
All three sets are taken from the replication data of \citet{vanheleneInferringGenderFirst2024}, which distributes them in a common format \citep{vanheleneReplicationDataInferring2024}.
Prenomen is run unchanged over the names in each set, with the dictionaries and the bypass on, and its output is scored against each set's manually determined gold label.
The HemOnc set is run with its accompanying country codes; the other two sets provide none and are run without.
Because every study also published the predictions of the commercial and open-source tools it tested, we recompute those tools' accuracy and coverage on the same gold names (Section~\ref{sec:benchmark}).
For the HemOnc set we additionally break accuracy down by affiliation country, reproducing the axis on which \citet{vanheleneInferringGenderFirst2024} found the largest disparities.

Two further benchmarks compare Prenomen with the LLM-based studies.
\citet{dominguez-diazComparativeAnalysisAutomatic2024} gave their models full names, whereas the Santamaría set distributed by \citet{vanheleneInferringGenderFirst2024} contains first names only.
The set is therefore rebuilt from the original release of \citet{GenderGapSTEMPublicationAnalysisName_gender_inference2024}, keeping the 5{,}779 people with a gold label, the population of that study, and Prenomen is run on their full names (Section~\ref{sec:llm_santamaria}).
The GPT models, Gender API and Namsor were not re-run; their figures are taken as published by \citet{dominguez-diazComparativeAnalysisAutomatic2024}.
\citet{herrero-solanaInferringGenderAuthor2026} released both their gold set, 194{,}535 given-name--country pairs from Wikidata labelled with the gender that holds at least 70\% of each pair's occurrences, and the predictions of all 25 local models they evaluated.
We run Prenomen over the same pairs, a given name and its country with no surname, and score every method with their headline metric, the macro-$F_1$ over the two classes with an \emph{Unknown} answer, the equivalent of a Prenomen \emph{not retrievable}, counted as an error (Section~\ref{sec:herrero}).

\paragraph{Metrics.}
The same measures are used on every gold set.
\emph{Coverage} is the share of gold names or authors that a method labels rather than leaving undetermined; for Prenomen an undetermined name is a \emph{not retrievable} answer.
\emph{Accuracy on answered names} is the share of the labelled ones that match the gold label, and \emph{overall accuracy} is the share of all of them labelled correctly, so that an unanswered name counts as an error.
Where a study reports macro-$F_1$, the mean of the women's and the men's $F_1$, we report it with an unanswered name counted as a miss.

\subsection{Independent validation against Wikidata}\label{sec:validation}

The gold set is built from Wikidata \citep{vrandecicWikidataFreeCollaborative2014}, whose curated \emph{sex or gender} property is not derived from names and so does not share the failure modes of the pipeline it evaluates.
On 30 June 2026, we extracted every Wikidata item that carries both an \emph{ORCID iD} and a gender, 742{,}312 items.
Matching their ORCID identifiers to OpenAlex authors in the snapshot of 27 February 2026 \citep{priemOpenAlexFullyopenIndex2022} keeps only people with a publication record, so that the gold set is made of scientific authors, the population the pipeline is built for, rather than of all people with a name.
OpenAlex also supplies each author's name as it appears on their publications and their affiliation countries, and the match yields 708{,}140 authors.
Of these, 295 have a Wikidata value other than \emph{male} or \emph{female}.
Because the pipeline's label space is binary (Section~\ref{sec:scope}), those 295 authors fall outside what it can predict, and we exclude them rather than score a prediction the pipeline is not designed to make.
OpenAlex records each name as a single string, which is split into a given name and a family name.
Surname particles (\emph{van}, \emph{de la}, \emph{al}) and trailing initials are kept with the family name, and the last word of a multi-word given name is moved to the family name when, across the authors of the OpenAlex snapshot, that word opens a given name in fewer than a quarter of its occurrences.
On a random sample of 1{,}000 gold authors, the family name obtained in this way matches the one the authors declare in their ORCID record for 94.1\% of them.
Authors whose given name is recorded only as initials, such as \emph{M.} or \emph{J.~P.}, are then removed, 41{,}669 in all, because an initial carries no information on gender for the model.
The Wikidata gold set is therefore 666{,}176 authors, of whom 414{,}245 carry a \emph{male} and 251{,}931 a \emph{female} Wikidata value.
The gold set has two limitations.
First, only authors notable enough to have a Wikidata entry with a stated gender are labelled.
Second, the Wikidata property \emph{sex or gender} (P21) does not distinguish sex from gender and is entered by Wikidata editors rather than self-identified by the authors.
On this set we additionally report per-class precision, recall and $F_1$, and error rates by subgroup to locate systematic failures.

Wikidata authors are notable by construction, and our prompt passes both the first and the last name (\cref{app:prompt}), so a model may recognise the person rather than infer from the name.
A memorisation check tests for this by re-running a sample of 47{,}060 gold authors with the last name withheld (\cref{app:contamination}).

\section{Results}\label{sec:results}

This section reports Prenomen's accuracy against the commercial services, against the LLM-based studies, and against the Wikidata gold set, then isolates what the dictionary bypass, the choice of model, and the dictionary evidence each contribute.

\subsection{Benchmark against commercial services}\label{sec:benchmark}

\begin{figure}[t]
  \centering
  \includegraphics[width=0.95\linewidth]{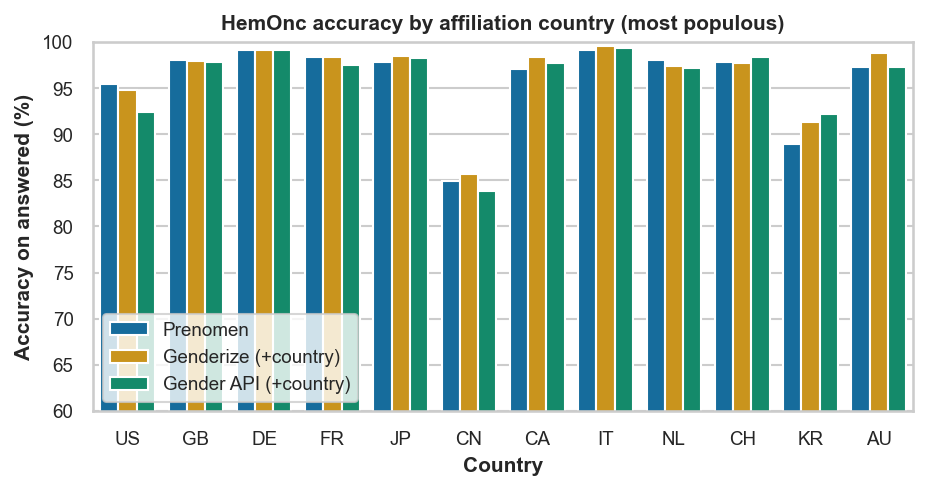}
  \caption{HemOnc accuracy by affiliation country (most populous shown): Prenomen
  against the country-aware Genderize and Gender API. Prenomen follows the same
  regional profile, including the East Asian dip.}
  \label{fig:benchmark_regional}
\end{figure}

\Cref{tab:benchmark} reports the results of Prenomen, Genderize, Gender API, and the \texttt{gender} R package on the three external gold sets, every method scored on the same names.
On the country-annotated HemOnc set Prenomen reaches 96.4\% accuracy on answered names at 96.6\% coverage, on par with Genderize (96.5\% at 94.0\% coverage) and above Gender API (95.6\% at 96.8\%).
On the two sets without country information, it is the most accurate method on Santamaría, at 94.0\% (above Genderize's 93.2\% and Gender API's 92.8\%), and second on Sebő, at 97.9\% against Gender API's 98.1\% and Genderize's 97.7\%.
On both sets Prenomen labels slightly fewer names than Gender API, 94.7\% and 98.8\% against 96.8\% and 99.3\%.
On HemOnc, the open-source \texttt{gender} R package reaches 97.6\% and 92.6\% accuracy with its two reference datasets, but labels only 73\% and 67\% of the names, against 96.6\% for Prenomen.
\Cref{fig:benchmark_regional} resolves the HemOnc result by affiliation country: Prenomen follows the commercial services across regions and shows the same East Asian dip that \citet{vanheleneInferringGenderFirst2024} report, rather than an issue unique to our method.
Scoring per name gives a rare name the same weight as a very common one.
\citet{vanheleneInferringGenderFirst2024} instead score per author, counting a name once for each author with it, and counting an unanswered name as an error.
In that setting, with every method scored on the same authors, Prenomen is within 0.1 points of the best commercial service on HemOnc and within 1.1 points on Santamaría and Sebő, and well above the \texttt{gender} R package (\cref{tab:vanhelene} in \cref{app:vanhelene}).
The next subsections compare Prenomen with the LLM-based alternatives.

\begin{table}[t]
  \centering
  \caption{Results on the HemOnc, Santamaría, and Sebő gold sets. Every
  method scored on identical names. \emph{Acc.}\ is accuracy on answered names (\%);
  \emph{Cov.}\ is the share of names the method labels rather than leaving undetermined (\%).
  For HemOnc the country-aware tool variants are shown, matching the pipeline's use of the
  affiliation country; the country-less Santamaría and Sebő sets use the bare tools.
  The indented rows are the pipeline ablations: the same pipeline with the dictionary
  bypass disabled (\cref{sec:ablation_bypass}), with the dictionaries removed
  (\cref{sec:incremental}), and with three alternative open models, the smallest of each family.}
  \label{tab:benchmark}
  \begin{tabular}{lrrrrrr}
\toprule
 & \multicolumn{2}{c}{HemOnc} & \multicolumn{2}{c}{Santamar\'ia} & \multicolumn{2}{c}{Seb\H{o}} \\
Method & Acc.\ & Cov. & Acc.\ & Cov. & Acc.\ & Cov. \\
\midrule
\textbf{Prenomen} (Qwen3.6-27B-FP8, $\tau = 0.85$) & 96.4 & 96.6 & 94.0 & 94.7 & 97.9 & 98.8 \\
\quad bypass off ($\tau = 0$)                      & 96.4 & 96.6 & 93.9 & 94.7 & 97.8 & 98.7 \\
\quad LLM only (dictionaries removed)              & 96.6 & 94.1 & 95.7 & 86.8 & 98.0 & 97.7 \\
\quad Qwen3.5-9B                                   & 96.8 & 94.3 & 95.0 & 92.4 & 98.3 & 98.1 \\
\quad Ministral-8B                                 & 94.7 & 99.9 & 92.0 & 99.5 & 97.2 & 99.9 \\
\quad Llama3.1-8B                                  & 95.4 & 99.9 & 93.6 & 99.3 & 97.6 & 99.7 \\
\midrule
Genderize                                          & 96.5 & 94.0 & 93.2 & 95.0 & 97.7 & 76.5 \\
Gender API                                         & 95.6 & 96.8 & 92.8 & 96.8 & 98.1 & 99.3 \\
gender R (SSA)                                     & 97.6 & 73.2 & --   & --   & --   & --   \\
gender R (IPUMS)                                   & 92.6 & 67.3 & --   & --   & --   & --   \\
\bottomrule
\end{tabular}

\end{table}

\subsection{Against GPT on the full-name Santamaría set}\label{sec:llm_santamaria}

\Cref{tab:santamaria_full} reports the full-name metrics of the Santamaría set beside the figures published for the same 5{,}779 people.
Given full names, Prenomen with Qwen3.6-27B reaches 93.9\% overall accuracy, answering 97.9\% of names at 95.9\% accuracy, against 90.7\% from first names alone (\emph{first name only} row of \cref{tab:santamaria_full}); across the six open models, overall accuracy ranges from 93.2\% to 95.5\%.
Every full-name configuration is above the 92.8\% that \citet{dominguez-diazComparativeAnalysisAutomatic2024} report for Gender API in their 2024 re-query, and above Namsor's 93.0\%.%
\footnote{The tool predictions distributed with the 2018 release score lower on the same people, Gender API at 80.2\% overall and 86.2\% coverage, because they record the services as they were in 2018.
We report the 2024 re-query of \citet{dominguez-diazComparativeAnalysisAutomatic2024} as the current state of the services.}
GPT-4o and GPT-3.5 remain ahead, at 96.1\% and 96.0\%: by 0.6 points over Prenomen with Mistral-Nemo-12B, and by 2.2 points over Prenomen with Qwen3.6-27B.
Overall accuracy, the metric of \citet{dominguez-diazComparativeAnalysisAutomatic2024}, counts an unanswered name as an error, and the GPT models answer every name.
On the names it answers, Prenomen with Qwen3.6-27B is 95.9\% accurate, 0.2 points below GPT-4o.
The models with the highest coverage come closest to the GPT models in overall accuracy: Mistral-Nemo-12B and Ministral-8B label every name and Llama3.1-8B 99.6\% of them, for 95.5\%, 94.8\% and 95.1\% overall accuracy.
The open cultural-consensus method of \citet{vanbuskirkOpenSourceCulturalConsensus2023} reaches a comparable accuracy on answered names, 95.4\% at 97.0\% coverage.
This figure is not an independent test.
The Santamaría--Mihaljević data are one of the 36 sources the method aggregates, so part of the evaluation set was available to it when the name--gender associations were estimated.

\begin{table}[t]
  \centering
  \caption{Full-name Santamaría--Mihaljević set ($N=5{,}779$).
  \emph{Cov.}\ is the share of names labelled (\%); \emph{Acc.\ (ans.)} is accuracy on labelled names and \emph{Acc.\ (all)} accuracy over all names with an unlabelled name counted as an error, the metric of \citet{dominguez-diazComparativeAnalysisAutomatic2024}.
  The Prenomen rows are run with the dictionaries and the bypass on, with each open model.
  The published rows are taken from the cited studies and were not re-run; the Gender API accuracy on labelled names is derived from its published 92.8\% and 1.0\% unclassified, and \citet{vanbuskirkOpenSourceCulturalConsensus2023} report on 5{,}778 names.}
  \label{tab:santamaria_full}
  \begin{tabular}{lrrr}
\toprule
Method & Cov. & Acc.\ (ans.) & Acc.\ (all) \\
\midrule
\multicolumn{4}{l}{\emph{Prenomen, full name (this study)}} \\
\quad Qwen3.6-27B & 97.9 & 95.9 & 93.9 \\
\quad Mistral-Nemo-12B & 100.0 & 95.5 & 95.5 \\
\quad Qwen2.5-14B & 97.8 & 95.7 & 93.5 \\
\quad Ministral-8B & 100.0 & 94.8 & 94.8 \\
\quad Qwen3.5-9B & 96.8 & 96.3 & 93.2 \\
\quad Llama3.1-8B & 99.6 & 95.5 & 95.1 \\
\multicolumn{4}{l}{\emph{Prenomen, first name only (this study)}} \\
\quad Qwen3.6-27B & 95.4 & 95.0 & 90.7 \\
\midrule
\multicolumn{4}{l}{\emph{Published, full name \citep{dominguez-diazComparativeAnalysisAutomatic2024}}} \\
\quad GPT-4o & 100.0 & 96.1 & 96.1 \\
\quad GPT-3.5-turbo & 100.0 & 96.0 & 96.0 \\
\quad Namsor & -- & -- & 93.0 \\
\quad Gender API & 99.0 & 93.7 & 92.8 \\
\multicolumn{4}{l}{\emph{Published \citep{vanbuskirkOpenSourceCulturalConsensus2023}}} \\
\quad Cultural consensus (open) & 97.0 & 95.4 & -- \\
\bottomrule
\end{tabular}

\end{table}

\subsection{Against the local LLMs of \texorpdfstring{\citet{herrero-solanaInferringGenderAuthor2026}}{Herrero-Solana et al.}}\label{sec:herrero}

\Cref{tab:herrero} places Prenomen beside the five strongest of the 25 local models, and their Qwen2.5-14B run, evaluated by \citet{herrero-solanaInferringGenderAuthor2026}, on their 194{,}535 Wikidata name--country pairs and with their metric.
Every model run inside Prenomen reaches at least the macro-$F_1$ of the best model of that study, 0.940 for Llama3.3-70B, a model five to nine times larger than our 8--14B ones.
The three Qwen models and Ministral-8B match it, at 0.941 to 0.944, while Mistral-Nemo-12B and Llama3.1-8B exceed it, at 0.951 and 0.954 with 99.9\% and 99.8\% coverage.
On the pairs they answer these two are 95.4\% and 95.7\% accurate, below the 96.1--96.5\% of the three Qwen models, which leave 3.5--4.9\% of the pairs unlabelled, and an unlabelled pair counts as an error under this metric.

Three of their models, Mistral-Nemo-12B, Llama3.1-8B and Qwen2.5-14B, are also among ours.
This allows the comparison to be decomposed.
Run LLM-only, with our prompt and structured decoding but no dictionaries, Mistral-Nemo-12B moves from their 0.939 to 0.943, Llama3.1-8B from 0.929 to 0.948, and Qwen2.5-14B from 0.831 to 0.926.
For Qwen2.5-14B the gain is almost entirely coverage, which rises from 70.8\% to 91.3\%; Llama3.1-8B, which already answered 98.1\% of the pairs in their set-up, gains mostly in accuracy on answered pairs, from 94.0\% to 95.3\%.
Our runs differ from theirs in the prompt, the structured decoding and the serving set-up at once, so the gain cannot be attributed to any one of these.
What the comparison does show is that the same model can answer far more pairs in one set-up than in another.
Much of the spread between models in the ranking of \citet{herrero-solanaInferringGenderAuthor2026} therefore reflects how readily each model answers, not only its accuracy on names.
Adding the dictionaries increases all three models further, to 0.951, 0.954 and 0.943, and lifts the other three as well, Qwen3.6-27B from 0.929 to 0.944, Qwen3.5-9B from 0.918 to 0.941 and Ministral-8B from 0.927 to 0.943, but not by the same route.
For the three Qwen models the gain comes through coverage, which rises from 93.0\% to 96.5\% for Qwen3.6-27B, from 91.3\% to 96.2\% for Qwen2.5-14B, and from 89.1\% to 95.1\% for Qwen3.5-9B, while their accuracy on answered pairs falls by 0.2 to 0.8 points, as the pairs they newly answer are harder ones.
The two Mistral models and Llama3.1-8B already answer nearly every pair without the dictionaries, 99.9\% for Mistral-Nemo-12B, 99.7\% for Llama3.1-8B and 98.2\% for Ministral-8B, and for them the gain comes through accuracy, which rises from 94.7\% to 95.4\%, from 95.3\% to 95.7\% and from 93.7\% to 94.8\%.
This reproduces on a second, pair-level gold set the result of \cref{sec:incremental} for Qwen3.6-27B, and the behaviour of Ministral-8B and Llama3.1-8B on the other gold sets (\cref{fig:operating_points}): the dictionaries add coverage to a model that abstains and accuracy to one that does not.
\citet{herrero-solanaInferringGenderAuthor2026} report that the World Gender-Name Dictionary used as a classifier leaves 56.7\% of their pairs unclassified, for a macro-$F_1$ of 0.56; inside Prenomen the same lexicon is useful as evidence for the model rather than as a classifier.
Their gold pairs keep only names for which one gender holds at least 70\% of occurrences; %
applied to our individual-level gold set, the same filter removes 0.6\% of authors, on whose names Prenomen is only 58.5\% accurate when it answers, and raises overall accuracy from 98.2\% to 98.4\%.

\begin{table}[t]
  \centering
  \small
  \caption{The Wikidata name--country set of \citet{herrero-solanaInferringGenderAuthor2026} ($N=194{,}535$ pairs, given name and country only).
  Macro-$F_1$ is their headline metric, over the two classes with an \emph{Unknown} answer (for Prenomen, \emph{not retrievable}) counted as an error.
  \emph{Cov.}, \emph{Acc.\ (ans.)} and \emph{Acc.\ (all)} are as in \cref{tab:santamaria_full}.
  \emph{Prenomen} is run with the dictionaries and the bypass on; \emph{Prenomen, LLM-only} is the same model with the dictionaries removed.
  Their rows are recomputed from the released predictions and show the five models with the highest macro-$F_1$, among them Mistral-Nemo-12B and Llama3.1-8B, plus Qwen2.5-14B; we run all three of these.
  All six of our models are shown in both configurations.}
  \label{tab:herrero}
  \begin{tabular}{llrrrr}
\toprule
 & Method & Macro-$F_1$ & Cov. & Acc.\ (ans.) & Acc.\ (all) \\
\midrule
\multirow{6}{*}{Prenomen} & Mistral-Nemo-12B & 0.951 & 99.9 & 95.4 & 95.3 \\
 & Llama3.1-8B & 0.954 & 99.8 & 95.7 & 95.6 \\
 & Qwen2.5-14B & 0.943 & 96.2 & 96.3 & 92.6 \\
 & Qwen3.6-27B & 0.944 & 96.5 & 96.1 & 92.8 \\
 & Ministral-8B & 0.943 & 99.6 & 94.8 & 94.4 \\
 & Qwen3.5-9B & 0.941 & 95.1 & 96.5 & 91.8 \\
\midrule
\multirow{6}{*}{\shortstack[l]{Prenomen,\\LLM-only}} & Mistral-Nemo-12B & 0.943 & 99.9 & 94.7 & 94.6 \\
 & Llama3.1-8B & 0.948 & 99.7 & 95.3 & 95.0 \\
 & Qwen2.5-14B & 0.926 & 91.3 & 97.0 & 88.5 \\
 & Qwen3.6-27B & 0.929 & 93.0 & 96.3 & 89.6 \\
 & Ministral-8B & 0.927 & 98.2 & 93.7 & 92.1 \\
 & Qwen3.5-9B & 0.918 & 89.1 & 97.3 & 86.7 \\
\midrule
\multirow{6}{*}{\shortstack[l]{Herrero-Solana\\et al.}} & Mistral-Nemo-12B & 0.939 & 95.4 & 96.6 & 92.1 \\
 & Llama3.1-8B & 0.929 & 98.1 & 94.0 & 92.2 \\
 & Qwen2.5-14B & 0.831 & 70.8 & 98.9 & 70.0 \\
 & Llama3.3-70B & 0.940 & 95.8 & 96.1 & 92.0 \\
 & Llama3.1-70B & 0.933 & 93.6 & 96.3 & 90.1 \\
 & Gemma3-27B & 0.920 & 87.4 & 98.2 & 85.8 \\
\bottomrule
\end{tabular}

\end{table}

\subsection{Accuracy against the Wikidata gold set}\label{sec:accuracy}

\Cref{tab:metrics} reports performance on the 666{,}176-author Wikidata gold set.
Coverage is 99.7\%, and overall accuracy is 98.2\%, or 98.5\% when not accounting for the 0.3\% of authors labelled (\emph{not retrievable}).
Both classes are recovered with high fidelity: $F_1 = 0.986$ for male and $F_1 = 0.978$ for female authors; precision exceeds recall for male authors, and the two are nearly equal for female authors.
Macro- and micro-averaged $F_1$ agree closely, at 0.982 and 0.983, so the aggregate figure is not carried by the larger class.
The ratio of the women's to the men's $F_1$, the fairness criterion of \citet{guarigliamiglioreImprovingFairNamebased2025}, is 0.992; their fairness-calibrated tool reaches 0.95 and 0.96 on their two datasets in its recommended configuration, and 0.98--1.00 only at thresholds that lower its accuracy to 0.73 and 0.62, although the populations differ from ours.
This ratio is a global figure: error rates differ across countries (\cref{sec:subgroups}), and the ratio is not estimated for each country.
This result corroborates the accuracy level of the benchmarks on an independent gold set more than sixty times larger than any of the three tool-comparison sets.
Nor is the accuracy inflated by the model recognising notable authors.
With the last name withheld, accuracy on the names that no dictionary covers is unchanged (McNemar $p = 0.87$), and the last name mainly raises coverage (\cref{app:contamination}).
The model's self-reported confidence is well calibrated but detects its own errors only moderately; the analysis is reported in \cref{app:calibration}.

\begin{table}[t]
  \centering
  \caption{Classification performance on the 666{,}176-author ORCID--Wikidata gold set.
  Precision, recall and $F_1$ are reported per class with support, alongside macro/micro
  averages, overall accuracy, coverage (fraction of gold authors for which Prenomen
  emits a definite label rather than \emph{not retrievable}), and accuracy on answered cases.}
  \label{tab:metrics}
  \begin{tabular}{lrrrr}
\toprule
Class & Precision & Recall & $F_1$ & Support \\
\midrule
male & 0.989 & 0.983 & 0.986 & 414,245 \\
female & 0.978 & 0.979 & 0.978 & 251,931 \\
\midrule
macro avg & 0.984 & 0.981 & 0.982 & 666,176 \\
micro avg & 0.985 & 0.982 & 0.983 & 666,176 \\
\midrule
\multicolumn{4}{l}{Overall accuracy} & 0.982 \\
\multicolumn{4}{l}{Coverage} & 0.997 \\
\multicolumn{4}{l}{Accuracy on answered} & 0.985 \\
\bottomrule
\end{tabular}

\end{table}

\subsection{Effect of the dictionary bypass}\label{sec:ablation_bypass}

The dictionary bypass saves compute on the easy cases, but it may also change accuracy.
To separate the two we re-run the pipeline with the bypass disabled ($\tau = 0$, so every author is sent to the model) and re-score all four gold sets: %
the three external sets and the 666{,}176-author Wikidata gold.
\Cref{tab:benchmark} reports this bypass-off variant next to the production configuration on the three external sets; the Wikidata figures are given below.
The table also lists an LLM-only variant, which removes the dictionaries altogether and is examined in \cref{sec:incremental}.
The two configurations treat every author the dictionaries could not settle identically, since both send those names to the model; they can differ only on the authors the fast path resolves, those with dictionary confidence $c_{\text{dict}} \geq \tau$.
For those authors the bypass-on run keeps the dictionary's verdict and the bypass-off run the model's, so any difference between the two configurations comes from names on which a confident dictionary and the model disagree.
An accuracy gain under $\tau = 0$ would mean the dictionary was confidently wrong and the model recovered the name; a loss would mean the model erred or abstained on a name the dictionary had already settled correctly.
On the three external sets the two variants differ by at most a tenth of a point in accuracy or coverage, a handful of names in each case.
The same holds on the Wikidata gold set, more than sixty times larger than any of the external sets: with the bypass on or off, overall accuracy is 98.2\%, accuracy on answered names 98.5\%, and coverage 99.7\%.
The confident dictionary calls made by the fast path are therefore, in aggregate, as reliable as routing those names through the model, and the bypass saves compute without a loss in accuracy.
On the Wikidata gold set the fast path settles 64.1\% of authors before any model call, so more than half of the model calls are avoided with no measurable loss.

\begin{figure}[t]
  \centering
  \includegraphics[width=\linewidth]{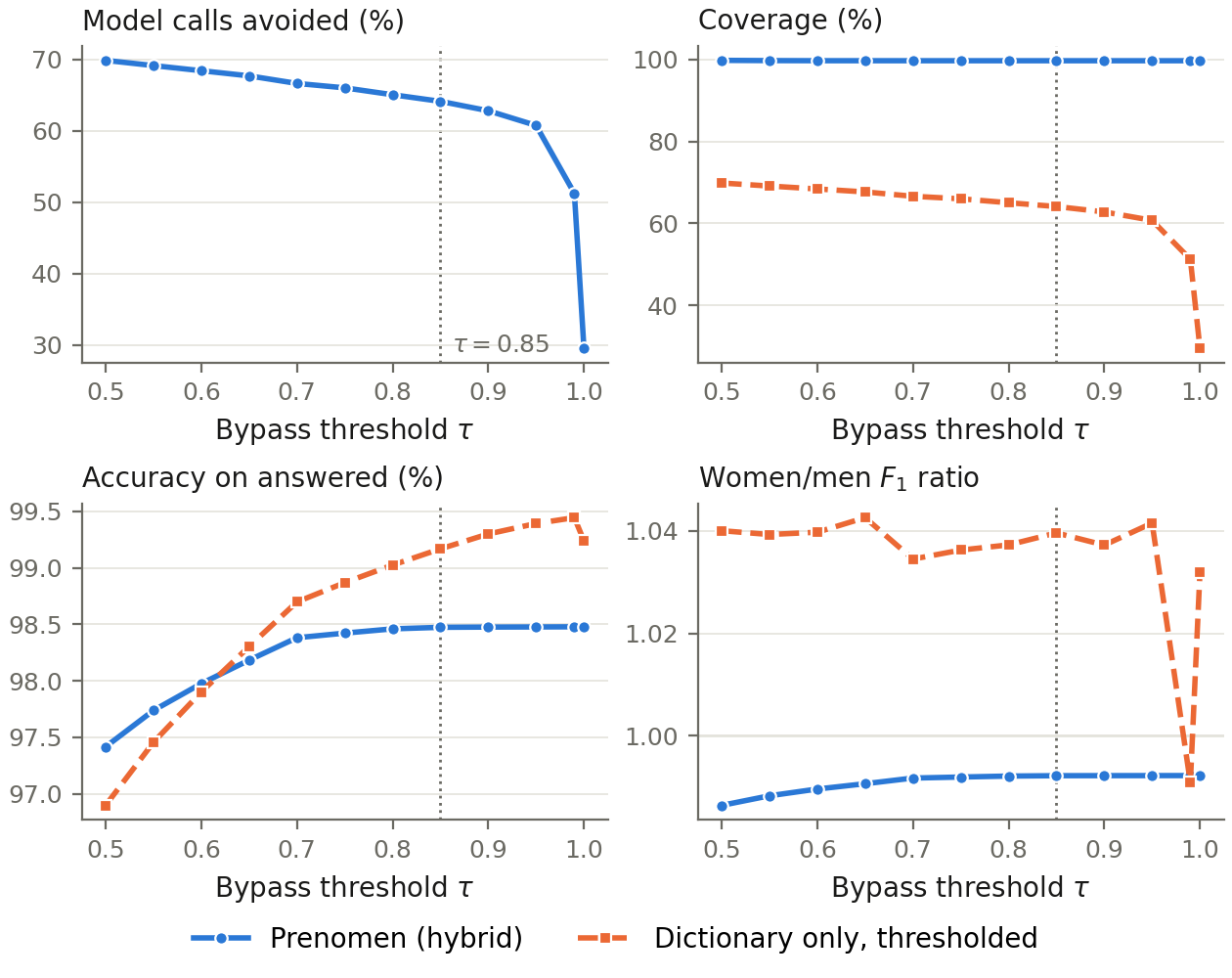}
  \caption{Sensitivity to the dictionary-bypass threshold $\tau$ on the Wikidata gold set ($N=666{,}176$), re-scored from the bypass-off run.
  \emph{Prenomen (hybrid)}: dictionary verdict when $c_{\text{dict}} \geq \tau$, the model's answer otherwise (the production rule; dotted line at $\tau = 0.85$).
  \emph{Dictionary only, thresholded}: dictionary verdict when $c_{\text{dict}} \geq \tau$, no label otherwise, the rule calibrated by \citet{guarigliamiglioreImprovingFairNamebased2025}.
  The $F_1$ ratio is women's over men's $F_1$, computed over all gold authors with an unlabelled author counted as a miss.}
  \label{fig:tau_sweep}
\end{figure}

The threshold $\tau = 0.85$ was set by hand rather than tuned, so \cref{fig:tau_sweep} re-scores the bypass-off Wikidata run at thresholds from 0.5 to 1.0, with no model rerun: each author takes the dictionary verdict when $c_{\text{dict}} \geq \tau$ and the model's answer otherwise.
Above $\tau \approx 0.7$ the threshold changes only the cost.
Coverage stays at 99.7\%, accuracy on answered names at 98.4--98.5\%, and the ratio of the women's to the men's $F_1$, the fairness criterion of \citet{guarigliamiglioreImprovingFairNamebased2025}, at 0.992, while the share of authors resolved without a model call falls from 66.6\% at $\tau = 0.7$ to 60.7\% at $\tau = 0.95$.
Below 0.7 the dictionaries start to override the model on names for which they are only weakly decisive, and accuracy and the $F_1$ ratio fall together, to 97.4\% and 0.986 at $\tau = 0.5$.
Because the curves are flat across the plateau, choosing $\tau$ on the gold set on which it is then scored does not flatter the result.
The figure also scores the rule that \citet{guarigliamiglioreImprovingFairNamebased2025} calibrate: a thresholded dictionary that leaves every name below $\tau$ unlabelled.
There the threshold has the most impact, trading coverage for accuracy: %
accuracy on answered names climbs from 96.9\% to 99.4\% as $\tau$ rises from 0.5 to 0.95, while coverage falls from 69.8\% to 60.7\%.
In the hybrid no name below the threshold goes unlabelled, so this trade-off disappears, and a fairness-calibrated bypass threshold would have nothing to tune.
In Prenomen their criterion applies instead to the abstention decision, for which a threshold on the model's confidence trades coverage for accuracy (\cref{app:calibration}).

\subsection{What does the model add over the dictionaries?}\label{sec:incremental}

The pipeline injects dictionary evidence into the prompt.
The reported accuracy may therefore be the dictionaries' own accuracy, and the model an expensive way to echo a lookup table.
The bypass ablation does not answer this, because the model still receives the dictionary evidence.
Two further experiments address the question.
First, we re-use the bypass-off runs, in which every author reached the model and each author's record holds both the model's prediction and the per-source dictionary evidence the model was shown, to score a \emph{dictionary-only} setting against the model on identical authors: the reliability-weighted dictionary verdict of \cref{sec:inference}, abstaining whenever no source matches.
Second, we re-run the same model over the same authors in an \emph{LLM-only} configuration, with all four dictionaries removed from the pipeline: no index is loaded and no lookup is performed, so the prompt's conditional evidence block renders nothing and the model sees only the name and, where available, the affiliation country.
The two model settings are paired author by author on the same gold sets.
\Cref{tab:baselines} reports all three.

The dictionaries are neither as broad nor as accurate as the pipeline built on them.
They return a usable verdict for 69.8\% of the Wikidata gold set and 80.0--92.0\% of the smaller external sets, and on the authors for whom they do return a label they are 92.3--96.9\% accurate; the model, scored on those same authors with the evidence, is 94.2--98.4\% accurate.
On the 200{,}934 Wikidata authors for whom no dictionary returns anything (30.2\% of the set), the model answers 99.2\% of them at 98.6\% accuracy.
For these authors there is no dictionary evidence to withhold, so the two model settings receive identical prompts.
Their answers agree (paired McNemar $\chi^{2} = 0.0$, $p = 0.94$), which shows that re-running the model does not by itself change the results.
Differences between the settings on the dictionary-matched authors can therefore be attributed to the withheld evidence.

Where the dictionaries return a result, withholding their evidence changes what the model does, but not how well it does it.
LLM-only, Qwen3.6-27B answers 99.5\% of the Wikidata authors matched by at least one dictionary rather than 99.9\%, and 88.8--98.1\% rather than 97.5--99.5\% on the external sets.
Its accuracy on the names it does answer moves the other way, from 98.4\% to 98.7\% on Wikidata and from 94.2--98.2\% to 96.1--98.3\% externally, because the names it leaves unlabelled are the hard ones.
Restricting the comparison to authors answered in both settings removes that selection effect, and almost nothing survives it: on the 661{,}764 such Wikidata authors the LLM-only setting is right where the evidence-shown setting is wrong 1{,}964 times against 1{,}591 in the opposite direction, a margin of 0.06 percentage points that reaches significance only at this sample size ($\chi^{2} = 38.9$, $p < 10^{-9}$), and on the three external sets the same test is not significant at all ($p = 0.07$--$0.84$).
The dictionary block therefore does not make the model more accurate on the names it would have answered anyway.
What it changes is the answer rate.
Over the whole Wikidata gold set, on which the model abstains on few names with or without the evidence, removing it lowers coverage by 0.3 points (99.7\% to 99.4\%) and overall accuracy by 0.1 points (98.2\% to 98.1\%) while \emph{raising} accuracy on answered names from 98.5\% to 98.7\%; on the external sets, where the model abstains more, the loss of coverage is larger.
Taken with the bypass ablation, the inclusion of the dictionaries brings two advantages.
The fast path spares more than half of the model calls, and the evidence in the prompt converts most of the abstentions it removes into correct answers.

Of the 242{,}289 Wikidata gold authors matched by exactly one dictionary, the fast path answers 235{,}528 (97\%) before any model call, so the 6{,}761 that do reach the model are the residue on which that single source was weak or contradictory.
They behave accordingly, with a median stated confidence of $0.85$ and 81.2\% accuracy on answered names, against $1.00$ and 98.7\% when the same population is sent to the model in full under bypass-off; the authors matched by two dictionaries show the same effect more mildly, at 91.0\% against 98.4\%.
Names that no dictionary matches cannot be bypassed at all, and their figures are identical in the two runs (200{,}934 authors, median confidence $0.99$, 98.6\% accuracy in both), which is what identifies the gap as selection by the fast path rather than any effect of the evidence itself.
Two things follow.
The dictionary-matched authors on the production LLM path are the hardest slice of the gold set rather than the best-supported one, so a low confidence there reflects a genuinely ambiguous name rather than a model failing to use what it was given.
And the accuracy of the LLM stage in isolation cannot be read off the production run, because the fast path has already removed the easy names from it; the bypass-off runs of \cref{tab:baselines} are the ones that measure the model.

\begin{table}[t]
  \centering
  \caption{Incremental value of the LLM stage over the dictionaries alone (\%).
  The first two settings are scored on the bypass-off runs, so every author is analysed by the model; the third is a separate run of the same model over the same authors with the dictionaries removed from the pipeline, paired author by author.
  Each gold set is split by whether any dictionary returned a usable verdict, and the two shares of the set follow the set name in parentheses.
  \emph{Cov.}\ is the percentage of authors answered and \emph{Acc.}\ the accuracy on answered names, both within that subset.
  The dictionary-only setting has no answer where no dictionary matches; the two model settings coincide there because neither prompt carried a dictionary block.}
  \label{tab:baselines}
  \small
  \begin{tabular}{llrrrr}
\toprule
 & & \multicolumn{2}{c}{Dictionaries matched} & \multicolumn{2}{c}{No dictionary match} \\
\cmidrule(lr){3-4}\cmidrule(lr){5-6}
Gold set & Arm & Cov. & Acc. & Cov. & Acc. \\
\midrule
\multirow{3}{*}{Wikidata \emph{(69.8 / 30.2)}}
 & dictionary only       & 100.0 &  96.9 &   0.0 &    -- \\
 & LLM, evidence shown   &  99.9 &  98.4 &  99.2 &  98.6 \\
 & LLM only              &  99.5 &  98.7 &  99.2 &  98.6 \\
\midrule
\multirow{3}{*}{HemOnc \emph{(89.2 / 10.8)}}
 & dictionary only       & 100.0 &  95.4 &   0.0 &    -- \\
 & LLM, evidence shown   &  99.5 &  97.4 &  73.2 &  86.2 \\
 & LLM only              &  96.6 &  97.6 &  73.6 &  86.2 \\
\midrule
\multirow{3}{*}{Santamar\'ia \emph{(92.0 / 8.0)}}
 & dictionary only       & 100.0 &  92.3 &   0.0 &    -- \\
 & LLM, evidence shown   &  97.5 &  94.2 &  63.5 &  88.2 \\
 & LLM only              &  88.8 &  96.1 &  64.7 &  88.5 \\
\midrule
\multirow{3}{*}{Seb\H{o} \emph{(80.0 / 20.0)}}
 & dictionary only       & 100.0 &  96.8 &   0.0 &    -- \\
 & LLM, evidence shown   &  99.4 &  98.2 &  96.0 &  96.5 \\
 & LLM only              &  98.1 &  98.3 &  96.2 &  96.7 \\
\bottomrule
\end{tabular}

\end{table}

\subsection{Where the pipeline fails}\label{sec:subgroups}

\begin{figure}[t]
  \centering
  \includegraphics[width=0.92\linewidth]{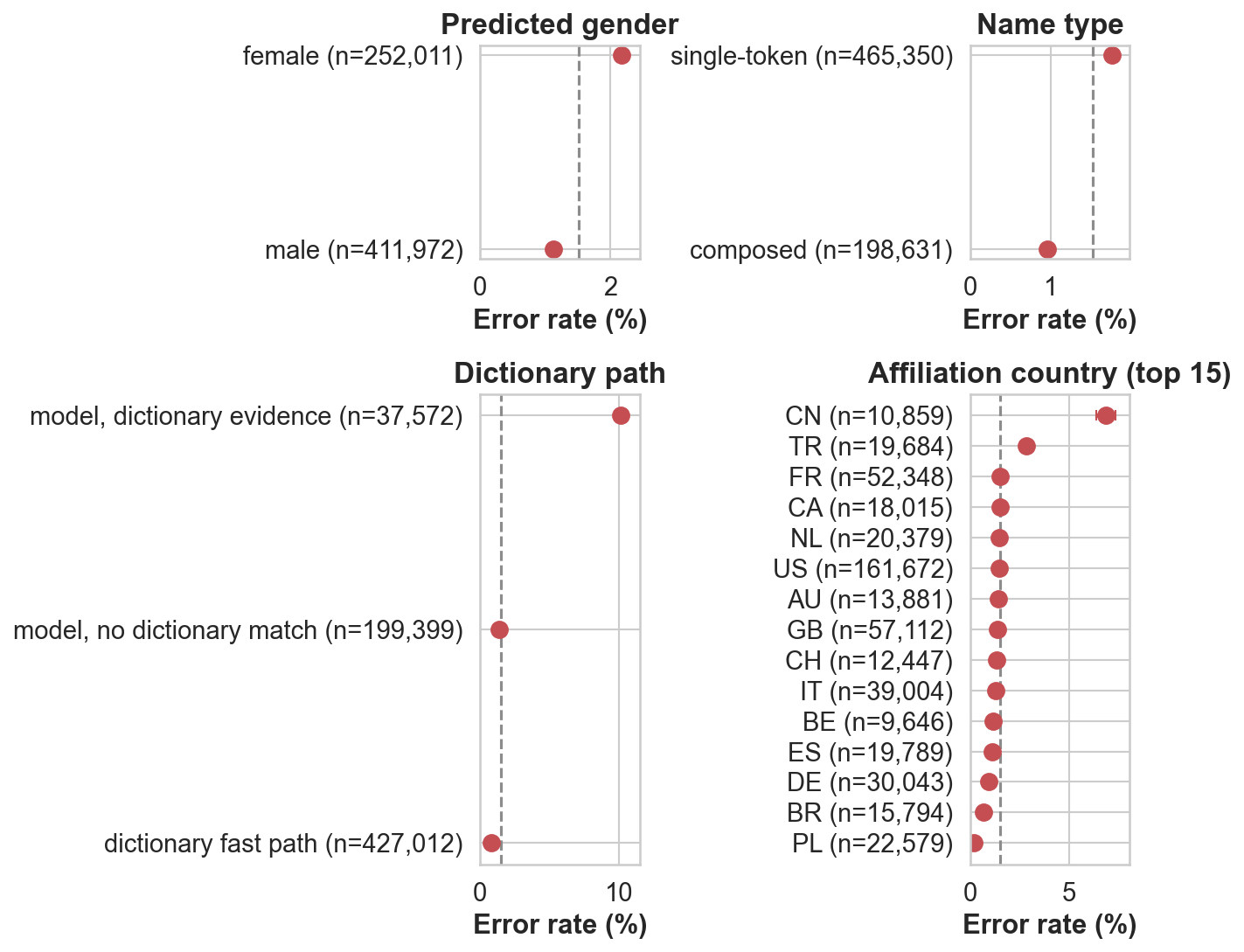}
  \caption{Error rates on the answered Wikidata gold authors ($N=663{,}983$) by predicted gender, name type, dictionary path, and affiliation country (the fifteen most common), with 95\% Wilson intervals.
  The dashed line is the overall error rate; the horizontal axes differ between panels.
  Name type leaves out the two names written in CJK characters.}
  \label{fig:subgroup}
\end{figure}

\Cref{fig:subgroup} breaks the error rate on the 663{,}983 answered Wikidata gold authors down by subgroup, against an overall rate of 1.5\%.
Error is higher for authors predicted female than for those predicted male, 2.2\% against 1.1\%, and lower for composed given names than for single ones, 1.0\% against 1.8\%, plausibly because a second given name adds gender evidence.
Names that the fast path settles are wrong 0.8\% of the time and names that no dictionary contains 1.4\%, but the 37{,}572 authors who reach the model with dictionary evidence are wrong 10.2\% of the time: they are the residue of weak or conflicting evidence described in \cref{sec:incremental}.
Among the fifteen most common affiliation countries, error ranges from 0.2\% for Poland to 2.8\% for Turkey, with China the outlier at 6.9\%, the same East Asian gap that the commercial tools show on HemOnc (\cref{fig:benchmark_regional}).
These patterns identify the name types and regions where the pipeline is least reliable, and where targeted improvements would matter most.

Because the labels are mainly used to estimate the share of women in a population, the unevenness of the error matters more than its overall level.
On the answered gold authors, about 4{,}600 women are labelled male and about 5{,}500 men are labelled female, so the predicted share of women, 38.0\%, exceeds the gold share among the same authors, 37.8\%, by about 0.1 percentage points.
A share of women estimated within one country can be shifted by at most that country's error rate: by at most 2.8 points for the other fourteen countries of \cref{fig:subgroup}, but by up to 6.9 points for China.
The direction and size of this shift for each country, and the ratio of the women's to the men's $F_1$ for each country, are not estimated here, so gender-gap estimates for countries with high error, East Asian ones in particular, should include this warning.

\section{Discussion}\label{sec:discussion}

That an LLM can match the commercial name-to-gender services is no longer in doubt: it has been shown for hosted models \citep{alexopoulosGenderInferenceCan2023,dominguez-diazComparativeAnalysisAutomatic2024} and for local open ones \citep{herrero-solanaInferringGenderAuthor2026}, and our benchmarks reproduce it on five gold sets.

What this paper adds is an account of what the pipeline around the model contributes, and of where it still falls short.
The dictionary fast path resolves most names before any model call, and the remainder can be served by a model of 8--9B parameters at little cost in accuracy.
The regional profile of the errors mirrors that of the commercial tools, so the gain is in cost, control, and transparency, not in closing the East Asian accuracy gap, which remains an open problem for the whole field.

Errors that fall unevenly across genders and countries bias the quantities that the labels are used to estimate.
Overall the two directions of error nearly cancel, and the pipeline over-counts women by about 0.1 percentage points (\cref{sec:subgroups}), but the error is highest for authors affiliated in China, 6.9\% against at most 2.8\% for the other fourteen most common countries.
Romanised Chinese given names often carry little gender evidence \citep{vanbuskirkOpenSourceCulturalConsensus2023}.
Studies of women's participation in science that rely on name-based inference therefore risk misestimating the representation of women in East Asian research systems, unless the labels are corrected for country-specific error or the affected authors are reported separately.

The smallest model of each family keeps Prenomen at parity with the commercial tools (\cref{tab:benchmark}), and the six models stay close to one another on every gold set (\cref{fig:operating_points}).
The dictionary fast path answers most of each external set identically whichever model is loaded, so only the remainder reflects the model itself.
How the dictionaries contribute depends on the model.
The Qwen models abstain on part of the names, and for them the dictionaries raise coverage rather than accuracy (\cref{sec:incremental} for Qwen3.6-27B, \cref{sec:herrero} for all three); Qwen3.5-9B keeps the accuracy of the largest model on the names it answers.
Mistral-Nemo-12B, Ministral-8B and Llama3.1-8B answer almost every name, and for them the dictionaries raise accuracy instead (\cref{sec:herrero}), so their results rest more on the dictionary evidence.
The abstention rate is thus a property of each model, and the dictionary evidence lowers it.

Injecting dictionary frequencies into the prompt was meant to make the model more accurate.
The LLM-only ablations show that it does so only for the models that rarely abstain, by 0.4 to 1.1 points of accuracy on answered pairs on the set of \citet{herrero-solanaInferringGenderAuthor2026}, and that for the Qwen models the effect on accuracy is minimal.
For the Qwen models the dictionaries change whether the model answers at all: without them, these models abstain about twice as often, and the names they leave unlabelled are the hard ones.
Dictionaries therefore bring two benefits when used with an LLM.
Their inclusion in the prompt leads the model to label names it would otherwise leave unlabelled or, for a model that rarely abstains, to label them more accurately.
The fast path also removes most of the model calls.
For a similar pipeline, the lexicon is worth including for coverage and cost and, for models that rarely abstain, for accuracy.
The fast path also changes how such a pipeline should be monitored: once it has taken the names the lexicon settles cleanly, the model is left with a much harder remainder, and its accuracy on that slice should not be compared with the accuracy of the pipeline as a whole.

Set against \citet{herrero-solanaInferringGenderAuthor2026}, the closest study to ours, these results change three things.
First, inside Prenomen the dictionaries are a complement to the models rather than a rival: every model we ran scores at or above their best model on their own gold set, including models several times smaller.
Second, a leaderboard of bare models measures answer rate as much as accuracy on names: the same model answers far more pairs inside Prenomen than in their set-up (\cref{sec:herrero}), so a model should be chosen with the surrounding pipeline in place and judged on its abstention behaviour as well as on its accuracy.
Third, a gold set of aggregated name--country pairs and a gold set of individuals measure different things.
Restricting a gold set to names dominated by one gender removes exactly the authors on whom inference is hardest, so a benchmark of unambiguous names overstates accuracy on real authors, and our individual-level figure is the more conservative one (\cref{sec:herrero}).
Our memorisation check (\cref{app:contamination}) answers, for our gold set, the contamination risk they raise for theirs.

The comparison with GPT-4o on the full-name Santamaría set is the one in which Prenomen does not match the best alternative.
The gap is mostly abstention rather than error, since on the names it answers Prenomen is about as accurate as GPT-4o (\cref{sec:llm_santamaria}).
Whether abstaining on a hard name is a cost or a benefit depends on the downstream use, and a hosted model that always answers buys its extra points with the reproducibility, cost, and data-sharing problems that a local pipeline avoids.

The pipeline cannot identify non-binary authors, and restricting its label space to two genders plus an abstention does not repair that; it only stops the pipeline from claiming otherwise.

ORCID--Wikidata coverage is partial and non-random: it favours authors notable or active enough to appear in Wikidata with a curated gender, who skew toward certain countries, career stages, and eras.
The accuracy on the Wikidata gold set should therefore be read as accuracy on this validatable subpopulation.
It is also accuracy on authors with a written given name: the gold set excludes the authors recorded with initials only, who make up about 19\% of the authors in the OpenAlex snapshot, and from version 2.1 Prenomen labels them \emph{not retrievable} without a model call.
The gold label is also not a self-identification: Wikidata property P21 records \emph{sex or gender} as a single value, entered by editors, so agreement with it measures agreement with a third-party record rather than with the authors' own gender identity.
The size of the set nonetheless makes the estimates precise and the subgroup comparisons statistically meaningful, which a hand-annotated sample could not achieve at comparable cost.

\section{Conclusion}\label{sec:conclusion}

We have presented Prenomen, a free, self-hosted pipeline for inferring author gender that conditions a local open LLM on name--gender dictionaries, with a dictionary-only fast path that spares more than half of the model calls, and measured what each of its components contributes.
An LLM-only ablation, run with the dictionaries removed entirely, locates the value of that conditioning: for the Qwen models it buys coverage rather than accuracy, leaving the model about as correct on the names it answers either way, whereas the two Mistral models and Llama3.1-8B, which answer nearly every name regardless, gain 0.4 to 1.1 points of accuracy.
The model ablation shows that models of 8--9B parameters are enough for the task.
Benchmarked on identical names against Genderize, Gender API, and the \texttt{gender} R package using the public gold data of three prior tool-comparison studies, it reaches comparable accuracy.
On the Wikidata set of \citet{herrero-solanaInferringGenderAuthor2026}, every model we ran inside Prenomen matches or exceeds the best of their 25 local models, and the dictionaries raise every Qwen model through coverage, as they do for Qwen3.6-27B on our own gold set, and the two Mistral models and Llama3.1-8B through accuracy.
On the full-name Santamaría set it exceeds the current Gender API and Namsor figures and trails GPT-4o, mostly through abstention.
By using ORCID only as a bridge to Wikidata's curated gender property we confirmed these results on an independent, individual-level gold set of 666{,}176 authors, attaining 98.2\% accuracy, and showed that withholding the last name leaves accuracy on answered names unchanged.

We release Prenomen as open-source software, and the Wikidata gold set under restricted access for research, so that gender inference at this scale can be reported with independently validated accuracy rather than assumed trust.

\section*{Acknowledgments}\label{sec:acknowledgements}

Data curation and preparation were supported by the Methods and Engineering for Social Sciences and Humanities (MESSH) group of the Computational Social Sciences and Humanities Laboratory and by the Barcelona Supercomputing Center.
Earlier comparisons of the pipeline's accuracy were made against data shared by Prof.\ Bedoor AlShebli and her research team, to whom we are grateful.

\section*{Author contributions}

O.P.: Conceptualization, Methodology, Software, Formal analysis, Investigation, Data Curation, Writing -- Original Draft, Writing -- Review \& Editing, and Visualization.
A.F.C.T.: Data Curation, Writing -- Review \& Editing.
C.R.M.: Writing -- Review \& Editing, and Supervision.
\section*{Competing interests}

The authors have no competing interests.

\section*{Funding information}

O.P. and C.R.M. acknowledge a fellowship within the ``Generación D'' initiative, Red.es, Ministerio para la Transformación Digital y de la Función Pública, for talent attraction (C005/24-ED CV1), funded by the European Union NextGenerationEU funds through PRTR.
A.F.C.T. acknowledges funding from Grant RYC2023-042730-I by MICIU/AEI/10.13039/501100011033 and ESF+.

\section*{Data availability}

The Prenomen source code is available at \url{https://github.com/Oliph/prenomen} and archived on Zenodo \citep{philippePrenomenHybridDictionary2026}.
The Wikidata gold set is deposited at \url{https://doi.org/10.5281/zenodo.24744931}, together with the Prenomen predictions scored in this article.
It gives, for each of the 666{,}176 scored authors, the given name, the affiliation countries and the gold label; family names and all identifiers are removed.
The authors excluded from scoring (\cref{sec:validation}), the 295 with another Wikidata value and those with initials only, are not included.
A given name with affiliation countries and a gender label remains personal data under the GDPR, even when the sources are CC0, and the combination of the two is unique for most authors in the set.
The files are therefore under restricted access: access is granted on request, case by case, for scientific research (GDPR Article~89), under conditions of use that exclude re-identification, the assignment of gender to named individuals and redistribution.
The gold set is derived from OpenAlex and Wikidata, both released under CC0, and can be rebuilt in full with the same ORCID join.
The external gold sets of \citet{GenderGapSTEMPublicationAnalysisName_gender_inference2024}, \citet{seboPerformanceGenderDetection2021a}, and \citet{vanheleneInferringGenderFirst2024} are available on Harvard Dataverse \citep{vanheleneReplicationDataInferring2024}, and that of \citet{herrero-solanaInferringGenderAuthor2026} from the original publication.

\printbibliography

\clearpage
\appendix
\section*{Supplementary material}
\addcontentsline{toc}{section}{Supplementary material}
\setcounter{table}{0}
\setcounter{figure}{0}
\renewcommand{\thesection}{S\arabic{section}}
\crefalias{section}{appendix}
\renewcommand{\thetable}{S\arabic{table}}
\renewcommand{\thefigure}{S\arabic{figure}}

\section{The model prompt}\label{app:prompt}

The model is driven by a single template, rendered per author.
Text in \texttt{\{\{~\ldots~\}\}} is substituted with that author's values, and \texttt{\{\%~\ldots~\%\}} blocks are conditionals: the dictionary section appears only when at least one dictionary matched, and the affiliation line only when countries are present.
The instruction block is otherwise identical for every author.

\begin{lstlisting}
Given the name of the author, please identify the likely gender of the author.
    Consider the following instructions:

    - Provide the gender as either "male", "female", or "not retrievable".
    - Include a confidence score between 0.0 and 1.0 indicating how confident you are in your prediction.
    - Choose exactly one reasoning_code that best describes the primary basis for your prediction:
        "empirical_database" — name-gender database provided strong evidence (frequency ≥ 0.75)
        "cultural_origin"    — regional/cultural naming conventions were the decisive signal
        "linguistic_pattern" — morphological or phonological pattern of the name was used
        "ambiguous"          — signals conflict or evidence is weak (frequency < 0.60)
        "insufficient_data"  — not enough information to make a reliable determination
    - For composed names (e.g., "Jose María", "Emma Charles"), consider the combined meaning, as such names may indicate gender differently than their individual parts would suggest.
    - In many cultures (Chinese, Korean, Japanese, Vietnamese, Hungarian, etc.) the surname comes first and the given name second. The first_name/last_name fields in this prompt reflect the data as extracted and may not match that convention. If the country affiliation or the name itself suggests such a culture, assume the given name is whichever part carries gender signal in that naming system, without over-explaining the field order.

    The following name-gender databases were queried for this name:
    - {{ source }}: {{ gender }} (frequency ratio: {{ frequency }})
      [ ... one line per matched dictionary ... ]
    Frequency ratio interpretation: ≥ 0.90 = near-certain empirical evidence; 0.75–0.89 = strong evidence; 0.60–0.74 = moderate evidence; < 0.60 = ambiguous, apply linguistic judgement.
    Apply your own linguistic knowledge only when databases are absent, low-frequency, or contradictory.
    Summary — mean frequency ratio per gender: {{ gender }}: {{ mean_ratio }} ({{ n }} sources)[; ... one entry per gender found ...].

    The first name of the author is: {{ first_name }}.
    The last name of the author is: {{ last_name }}.
    The author is affiliated with institution(s) in: {{ countries }}.
    Use this as a soft hint for regional naming conventions, not as a hard constraint.

    Please return the response in **strict JSON format only**, with no additional text.
    Use the following structure:
    {
        "author": {
            "first_name": "...",
            "last_name": "...",
            "gender": "male/female/not retrievable",
            "confidence": 0.95,
            "reasoning_code": "empirical_database/cultural_origin/linguistic_pattern/ambiguous/insufficient_data"
        }
    }
\end{lstlisting}

\section{Confidence calibration}\label{app:calibration}

The pipeline reports a confidence alongside every label (\cref{sec:inference}), and this section records how far that number can be trusted.
We measure it on the bypass-off runs, where every author is sent to the model, so the recorded value is the model's own $c_{\text{LLM}}$ throughout rather than the dictionary score $c_{\text{dict}}$ that the production fast path stores for bypassed authors.
We score only the authors the model actually answered.
An abstention is an absent prediction rather than a wrong one, and the model attaches a near-zero confidence to it by construction, so counting abstentions as errors inflates the apparent discrimination roughly in proportion to how often the model abstains;
on the Wikidata gold set that choice alone moves the point-biserial correlation from $0.51$ to $0.35$.

\begin{figure}[H]
  \centering
  \includegraphics[width=0.5\linewidth]{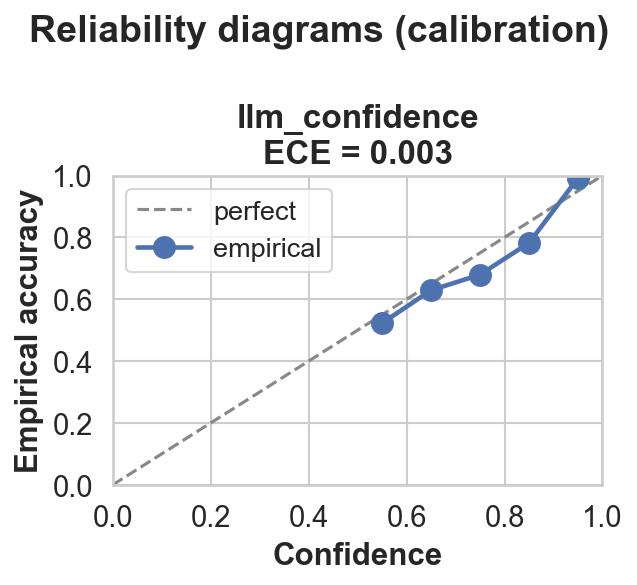}
  \caption{Reliability diagram for the model's self-reported confidence (empirical accuracy
  vs.\ stated confidence), on the bypass-off Wikidata run and on answered predictions only.}
  \label{fig:reliability}
\end{figure}

The Expected Calibration Error is $0.003$ on the Wikidata gold set and between $0.006$ and $0.024$ on the three external sets, and \cref{fig:reliability} shows the empirical accuracy tracking the stated confidence along the diagonal.
It is, however, only a moderate error detector, correlating with correctness at $r = 0.31$--$0.38$ across all four sets (\cref{tab:calibration}).
Most of the pipeline's error-flagging therefore comes from the abstention label rather than from the score.
Because the score is nonetheless calibrated, a single threshold still buys accuracy at a predictable cost in coverage:
abstaining below $0.97$ raises accuracy on answered authors from 98.5\% to 99.5\% while retaining 90.3\% of the Wikidata gold set.

\begin{table}[H]
  \centering
  \caption{Calibration and discrimination of the model's verbalised confidence $c_{\text{LLM}}$
  across the four gold sets, on the bypass-off runs and on answered predictions only.
  A lower ECE means the stated confidence is closer to the empirical accuracy it implies;
  a higher $r$ would mean the score flags errors better.
  All correlations are significant at $p < 10^{-6}$.}
  \label{tab:calibration}
  \begin{tabular}{lrrr}
\toprule
Gold set & $n$ & Point-biserial $r$ & ECE \\
\midrule
Wikidata & 664,031 & 0.350 & 0.003 \\
HemOnc & 10,186 & 0.309 & 0.012 \\
Santamar\'ia & 2,837 & 0.350 & 0.024 \\
Seb\H{o} & 2,957 & 0.375 & 0.006 \\
\bottomrule
\end{tabular}

\end{table}

\section{Memorisation check}\label{app:contamination}

Wikidata authors are notable by construction, and the prompt passes both the first and the last name (\cref{app:prompt}), so a model may recognise the person rather than infer from the name.
To test this, a seeded random sample of 50{,}000 authors, drawn before the initials-only authors were removed and of whom 47{,}060 remain in the Wikidata gold set, is re-run with the last name blanked, and each author's prediction is paired with the full-name run.

If the Wikidata accuracy were inflated by the model recognising notable people, it would fall when the last name is withheld, and most sharply on names that no dictionary contains.
It does not.
On the 14{,}282 dictionary-unmatched authors of the sample, accuracy on answered names is 98.6\% with the full name and 98.8\% without it, and a paired McNemar test finds no difference ($\chi^{2} = 0.0$, $p = 0.87$).
Over the whole sample, accuracy on answered names is 98.5\% with and without the last name.
This equality hides a selection effect: without the last name the model abstains on more of the hard names, and on the authors answered in both runs the full-name run is the more accurate one (right where the other is wrong 70 times against 35, $\chi^{2} = 11.0$, $p < 0.001$).

The difference is concentrated in the dictionary-matched authors.
Among the 32{,}700 of them answered in both runs, the full-name run is right where the blanked run is wrong 51 times, against 16 the other way ($\chi^{2} = 17.3$, $p < 10^{-4}$), a margin of 0.11 points.
The main effect of the last name is on coverage.
Without it, the model answers 99.3\% of the sample rather than 99.7\%, and 98.2\% rather than 99.2\% of the dictionary-unmatched authors.
The model therefore uses the surname as a cue, for instance to the cultural origin of a name, rather than as a key to a remembered person.
The Wikidata accuracy can thus be read as a measure of name-based inference.

\section{Name--gender dictionaries}\label{app:dictionaries}

\Cref{tab:dictionaries} lists the dictionaries and how each is keyed and read.
In the weighted score of \cref{eq:cdict} the two Chinese dictionaries and the Indian one count double relative to WGND: they cover fewer names but are reliable on the ones they do, so a match is strong evidence.
The two Chinese dictionaries share a single weight, split between them when both match.
Only WGND is filtered by the affiliation countries; the specialist dictionaries are read for every author.

\begin{table}[H]
  \centering
  \small
  \caption{Name--gender dictionaries. Each returns a single gender and a frequency ratio (the share of occurrences carrying that gender) when it matches.}
  \label{tab:dictionaries}
  \begin{tabularx}{\linewidth}{@{}>{\raggedright}p{0.25\linewidth} >{\raggedright}p{0.2\linewidth} >{\raggedright}p{0.1\linewidth} >{\raggedright\arraybackslash}X@{}}
    \toprule
    Dictionary & Size & Weight & Scope and notes \\
    \midrule
    WGND 2.0 \citep{raffoWGND202023} & 3.8M names, 195 countries & 1 & Romanised, global. Country-aware: affiliation codes filter the lookup, with a global fallback when no country overlaps. \\
    Chinese, pinyin \citep{shiOpenDatasetChinese2025a} & 96{,}797 names & 2, shared with the characters & Romanised Chinese. Gender and frequency from male/female occurrence counts. \\
    Chinese, characters \citep{shiOpenDatasetChinese2025a} & 1{,}051{,}891 names & & Han characters. As above, on character forms. \\
    Indian electoral rolls \citep{soodParsedIndianElectoral2022} & 197k names, 31 states & 2 & Romanised, India. Gender and frequency from male/female counts in the parsed rolls (full \texttt{naampy} table). \\
    \bottomrule
  \end{tabularx}
\end{table}

\section{Per-author scoring of the external sets}\label{app:vanhelene}

\citet{vanheleneInferringGenderFirst2024} score per author rather than per name: a first name that occurs $k$ times counts $k$ times, and an unanswered name counts as an error.
We reproduce their setting by weighting each name's prediction by its author frequency in the source data, and \cref{tab:vanhelene} adds Prenomen as a new row in their table.
Scored on all 32{,}968 HemOnc authors from first names alone, the tool figures reproduce those they publish exactly.
Prenomen uses the affiliation country, which only 24{,}929 of these authors carry, so the HemOnc column scores every method on those 24{,}929 authors.
On that subset the tools are shown both from first names alone, their primary mode, and given the affiliation country, a variant also distributed with their data.
Restricting the tools to the authors with a country lowers their accuracy by 0.3 to 1.3 points, and giving them the country lowers Genderize from 96.2\% to 95.4\% and raises Gender API from 95.8\% to 96.0\%.

\begin{table}[H]
  \centering
  \caption{Per-author overall accuracy (\emph{Acc.}, \%), reproducing the metric of
  \citet{vanheleneInferringGenderFirst2024} (correctly-labelled authors over all authors,
  a no-prediction counted as an error), and coverage (\emph{Cov.}, share of authors labelled, \%).
  Every method is scored on the same authors.
  HemOnc ($N=24{,}929$) is restricted to the authors with an affiliation country, which Prenomen (Qwen3.6-27B, production settings) uses; the \emph{(country)} rows are the tools given that country, the other tool rows their first-name-only mode.
  Santamaría ($N=5{,}779$) and Sebő ($N=6{,}131$) carry no country, and their tool rows reproduce the published figures exactly.}
  \label{tab:vanhelene}
  \begin{tabular}{lrrrrrr}
\toprule
 & \multicolumn{2}{c}{HemOnc} & \multicolumn{2}{c}{Santamar\'ia} & \multicolumn{2}{c}{Seb\H{o}} \\
\cmidrule(lr){2-3}\cmidrule(lr){4-5}\cmidrule(lr){6-7}
Method & Acc. & Cov. & Acc. & Cov. & Acc. & Cov. \\
\midrule
\textbf{Prenomen} & 96.1 & 98.1 & 91.7 & 95.6 & 96.9 & 98.8 \\
\midrule
Genderize & 96.2 & 98.8 & 92.5 & 97.3 & 86.2 & 88.2 \\
Gender API & 95.8 & 98.7 & 92.8 & 98.2 & 98.0 & 99.5 \\
Genderize (country) & 95.4 & 97.5 & -- & -- & -- & -- \\
Gender API (country) & 96.0 & 98.7 & -- & -- & -- & -- \\
gender R (SSA) & 84.9 & 86.7 & -- & -- & -- & -- \\
gender R (IPUMS) & 78.5 & 82.8 & -- & -- & -- & -- \\
\bottomrule
\end{tabular}

\end{table}

\section{Operating points of all models}\label{app:operating_points}

\begin{figure}[H]
  \centering
  \includegraphics[width=\linewidth]{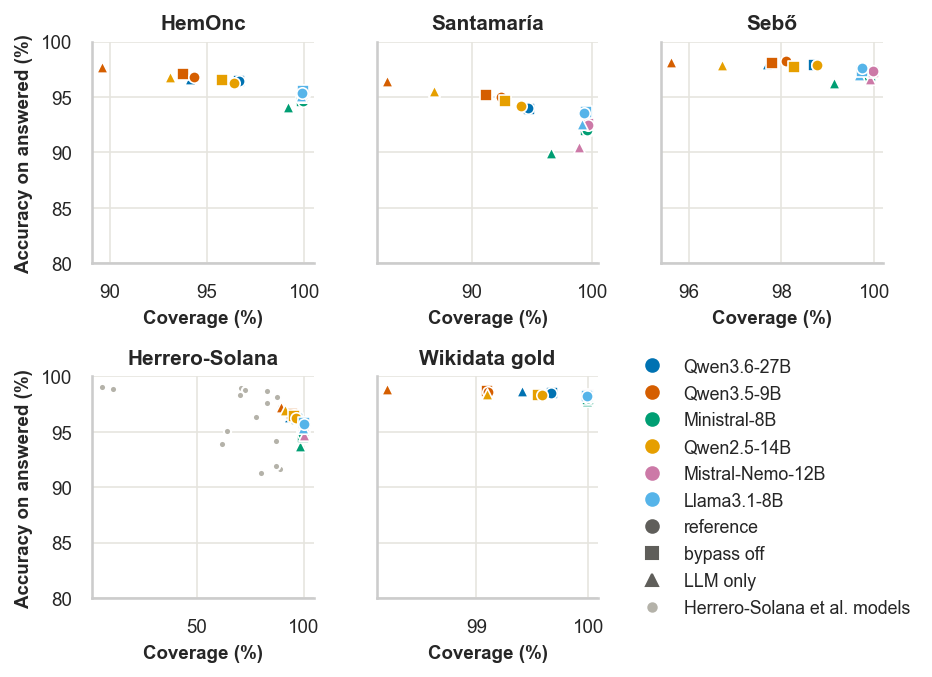}
  \caption{Coverage against accuracy on answered names for every model and pipeline configuration, on the five gold sets.
  Colour is the model; the marker is the configuration: production (dictionaries and bypass on), bypass off, and LLM only (dictionaries removed).
  On the Herrero-Solana set the grey points are the 25 local models evaluated by \citet{herrero-solanaInferringGenderAuthor2026}, recomputed from their released predictions.
  The horizontal axes differ between panels.}
  \label{fig:operating_points}
\end{figure}

\end{document}